\documentclass[conference]{IEEEtran}

\usepackage[T1]{fontenc}
\usepackage[utf8]{inputenc}
\usepackage{amsmath, amssymb}
\usepackage{siunitx}
\usepackage{bm}
\usepackage{graphicx}
\usepackage{cite}
\usepackage{booktabs}
\newcommand{\rev}[1]{#1}

\newcommand{\vect}[1]{\boldsymbol{#1}}
\newcommand{\mat}[1]{\mathbf{#1}}

\usepackage{eso-pic}
\begin{document}
\AddToShipoutPicture*{\put(45,22){\parbox{\dimexpr\paperwidth-90pt\relax}{\scriptsize\centering
\copyright~2027 IEEE. Personal use of this material is permitted. Permission from IEEE must be obtained for all other uses, in any current or future media, including reprinting/republishing this material for advertising or promotional purposes, creating new collective works, for resale or redistribution to servers or lists, or reuse of any copyrighted component of this work in other works.}}}

\title{Comparison of Different Estimation Schemes for Intraband Sensing of Multiple Targets}

\author{
  \IEEEauthorblockN{Lorenzo Bezzetto\IEEEauthorrefmark{1}\IEEEauthorrefmark{2},
                    Mario H. Casta\~{n}eda Garcia\IEEEauthorrefmark{1},
                    Richard A. Stirling-Gallacher\IEEEauthorrefmark{1},\\
                    Giuseppe Caire\IEEEauthorrefmark{2},
                    Sergi Duque\IEEEauthorrefmark{1}}
  \IEEEauthorblockA{\IEEEauthorrefmark{1}Huawei Heisenberg Research Center (Munich), Munich, Germany\\
                    \IEEEauthorrefmark{2}School of Electrical Engineering and Computer Science, TU Berlin, Berlin, Germany\\
                    \texttt{lorenzo.bezzetto@\{huawei.com, tu-berlin.de\}}}
}
\maketitle
\begin{abstract}
In this paper, we study estimation schemes for intraband sensing, in which the sensing signal occupies two separated frequency blocks at the edges of a band, for a bistatic \rev{multiple-input multiple-output (MIMO) orthogonal frequency-division multiplexing (OFDM)} link with multiple point targets. We compare this intraband case with that of a sensing signal with a contiguous frequency allocation with the same overall bandwidth and also a sensing signal occupying the full band. We compare three estimators: a conventional periodogram and two \rev{multiple signal classification (MUSIC)} variants, and assess them against the Cram\'er-Rao bound. With half of the spectrum and half of the energy, intraband with all three estimators retains the full-band range accuracy with only a minor performance degradation, while losing only a factor $\sqrt{2}$ in the angle and speed accuracy, due to the reduced energy, whereas the contiguous block is almost three times worse in range performance. With a single target, all estimators perform close to their bound. With five targets, the MUSIC-based schemes detect more targets and more accurately than the periodogram, and yield intraband performance close to the full band.
\end{abstract}

\section{Introduction}
\label{sec:intro}
Integrated sensing and communication (ISAC) is one of the defining new features envisioned for 6G networks: the infrastructure, waveform, and spectrum that traditionally carry only data will also enable the network to perceive its environment~\cite{toward}. In OFDM systems, the sensing accuracy is set by the resources of the communication system: the antennas for the angle, the observation time for the speed, and, above all, the bandwidth for the range. This is one of the reasons for the recent interest in the upper mid-band around \SI{7}{GHz}, where bands of several hundred MHz become available~\cite{baduge2025fr3}.

A frequency band, however, is rarely devoted entirely to sensing, and the pilots useful for sensing may cover only part of the band. Estimation theory indicates that the range accuracy depends not on the amount of spectrum but on the \rev{root-mean-square (RMS)} bandwidth of the frequencies used~\cite{wan2024limits}, so two blocks at the edges of the band keep the span of the full band while only occupying part of its spectrum. In the work presented here, both blocks are coherent, as they share the carrier and the radio-frequency chain. We refer to this allocation as \emph{intraband}. The gap comes at a cost: it creates strong sidelobes in the range response, which can make close targets ambiguous.

Recent works on intraband sensing, i.e., with silent sub-carriers inside a band, estimate range and velocity with a modified 2D \rev{fast Fourier transform (FFT)}~\cite{Robust} and with compressed sensing, which lowers the sidelobes of FFT-based processing~\cite{unlic}. Both consider a single target and a single antenna, so the angle is not estimated and the case of several targets is not addressed. In~\cite{xiao2024partial}, decimated sub-carriers over the full span achieve the full-band delay resolution with half of the bandwidth, at the price of a reduced unambiguous range. This requires a first stage with contiguous sub-carriers, and holds if the delay spread is below half of the unambiguous range. Only the delay is considered in~\cite{xiao2024partial}. For Wi-Fi, the sidelobes and secondary peaks resulting from gaps in the frequency band in the delay estimation are analyzed in~\cite{jeknic2026}.

The \rev{Cram\'er-Rao bound (CRB)} and the resolution limit of multiband delay estimation are derived in~\cite{wan2024limits}, where the optimal placement puts the sub-bands at the edges of the band, as in our considered allocation. These bounds are based only on the delay of a single-antenna system: angle and Doppler are not considered, and the bounds are not compared with estimators for multiple targets.

Other works focus on multiband sensing, which combines separate frequency bands to improve the range resolution. Limits and algorithms for OFDM are discussed in~\cite{yubo}, and carrier aggregation in~\cite{CAcoh}. With a large frequency gap, however, the coherence between the bands is lost, which limits the combination of the bands. In contrast, the two blocks of the intraband allocation are coherent, and we compare a contiguous and a two-block allocation of the same bandwidth in angle, range, and speed, with several targets and practical estimators, against a common theoretical bound.

In this paper, we study the frequency allocation of the sensing signal in a bistatic link in which a user equipment (UE) transmits a sensing signal and a base station (BS) receives it with a planar antenna array~\cite{bistatic}. The BS then estimates the angle, range, and speed of multiple targets. We compare three frequency allocations of a \SI{400}{MHz} band with three estimators.
The contributions of the paper are:
\begin{itemize}
  \item We evaluate a bistatic MIMO-OFDM sensing pipeline under three frequency allocations for the sensing signal: the full band, two blocks each with a quarter of the available bandwidth at the band edges (intraband), and one contiguous block of half of the available bandwidth (contiguous). The last one has the same overall bandwidth as intraband but half of its span, and thus isolates the effect of the span from that of the amount of bandwidth.
  \item We compare three estimators against the \rev{CRB}, with one and five point targets: a conventional periodogram, Beamspace MUSIC, which estimates angle and range separately, and Joint MUSIC, which estimates the parameters jointly.
  \item We explain the results with a simple accounting of energy and RMS bandwidth, confirmed by simulations: intraband recovers the full-band range accuracy with half of the energy for every estimator, while a contiguous block with the same overall bandwidth does not.
\end{itemize}

\section{System Model}
\label{sec:system}
We adopt the bistatic MIMO-OFDM setting and notation of our previous work~\cite{bezzetto2026fusion}, extended to multiple point targets.

\subsection{Signal Model}
\label{subsec:waveform}
A UE with a single antenna at position $\vect{p}_{\mathrm{TX}}$ acts as transmitter (TX), and a BS with position $\vect{p}_{\mathrm{RX}}$ acts as receiver (RX), separated by a line-of-sight distance $L$ (the baseline). The TX sends an OFDM signal on a carrier $f_c$, with $N$ sub-carriers spaced by $\Delta_f$, i.e., a bandwidth $B = N\Delta_f$, and $M$ OFDM symbols each of duration $T_s$ (values in Table~\ref{tab:params}). The unit-power \rev{quadrature phase-shift keying (QPSK)} symbol on sub-carrier $n$ and OFDM symbol $m$ is $s[n,m]$. The pilots, known at the RX, occupy every 128th sub-carrier in all symbols; $\mathcal{P}_{\mathrm{sc}}$ denotes the pilot sub-carriers.

\subsection{Propagation Model}
\label{subsec:channel}
The channel has $K$ single-bounce paths, each due to a point target at $\vect{p}_k$ with direction of arrival (DoA) $(\theta_k,\phi_k)$ at the RX, where $\theta$ is the azimuth and $\phi$ the elevation. With $r_{\mathrm{TX},k} = \|\vect{p}_k - \vect{p}_{\mathrm{TX}}\|$ and $r_{\mathrm{RX},k} = \|\vect{p}_k - \vect{p}_{\mathrm{RX}}\|$, the bistatic range and delay of path $k$ are
\begin{equation}
  r_k = r_{\mathrm{TX},k} + r_{\mathrm{RX},k}, \qquad \tau_k = \frac{r_k}{c},
  \label{eq:delay}
\end{equation}
and the bistatic Doppler shift is
\begin{equation}
  f_{D,k} = \frac{f_c}{c}\big(\hat{\vect{d}}_{\mathrm{TX},k} + \hat{\vect{d}}_{\mathrm{RX},k}\big)^T\vect{v}_k,
  \label{eq:doppler}
\end{equation}
where $\hat{\vect{d}}_{\mathrm{TX},k}$ and $\hat{\vect{d}}_{\mathrm{RX},k}$ are the unit vectors from the target towards TX and RX respectively, and $\vect{v}_k$ is its velocity. The speed reported in the results is the bistatic radial speed $\lambda f_{D,k}/2$. The amplitude follows the bistatic two-way free-space path loss~\cite{bistatic},
\begin{equation}
  \alpha_k = \frac{\sqrt{\sigma_k}\,\lambda}{(4\pi)^{3/2}\,r_{\mathrm{TX},k}\,r_{\mathrm{RX},k}},
  \label{eq:radar_eq}
\end{equation}
with $\sigma_k$ the scattering cross-section of the target. The cross-section and the reflection phase of each target are assumed constant over the whole band, so that the echo is coherent across all sub-carriers.

\begin{figure}[!t]
  \centering
  \includegraphics[width=0.8\columnwidth]{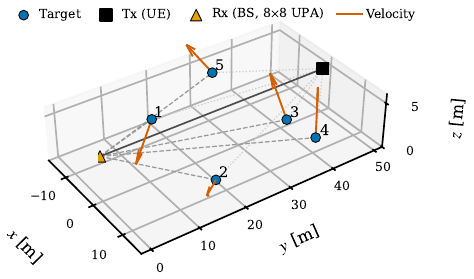}
  \caption{One simulated scene: TX (UE), RX (BS, $8\times8$ UPA), and the five point targets with their velocity vectors (height not to scale).}
  \label{fig:scenario}
\end{figure}

Different placements of the targets are considered by generating different scenes, with the five point targets placed uniformly within a large cuboid (one scene is shown in Fig.~\ref{fig:scenario}), at least \SI{1}{m} beyond the baseline in bistatic range ($r_k - L \geq \SI{1}{m}$), which keeps the position of the targets well conditioned (please refer to Section~\ref{subsec:positioning}).

The RX has an $N_{\mathrm{az}}\times N_{\mathrm{el}}$ uniform planar array (UPA) centered at $\vect{p}_{\mathrm{RX}}$, with $N_{\mathrm{RX}}$ elements and spacing $d = \lambda/2$, whose steering vector is
\begin{equation}
  \vect{a}(\theta,\phi) = e^{j\frac{2\pi}{\lambda}\vect{p}_{\mathrm{az}}\sin\theta\cos\phi}\otimes e^{j\frac{2\pi}{\lambda}\vect{p}_{\mathrm{el}}\sin\phi},
  \label{eq:steering}
\end{equation}
where $\vect{p}_{\mathrm{az}} = d[0,1,\dots,N_{\mathrm{az}}{-}1]^T$, $\vect{p}_{\mathrm{el}} = d[0,1,\dots,N_{\mathrm{el}}{-}1]^T$, and $\otimes$ is the Kronecker product.

\subsection{Received Signal and Noise Model}
\label{subsec:received}
Assuming perfect synchronization between TX and RX, the signal received on sub-carrier $n$ and symbol $m$ is
\begin{multline}
  \vect{y}[n,m] = \sum_{k=1}^{K}\alpha_k\,\vect{a}(\theta_k,\phi_k)\,e^{-j2\pi(f_c + n\Delta_f)\tau_k}\\
  \times\, e^{j2\pi mT_sf_{D,k}}\,s[n,m] + \vect{n}[n,m],
  \label{eq:received_tensor}
\end{multline}
with $\vect{n}[n,m]\sim\mathcal{CN}(\vect{0},\sigma_n^2\mat{I})$.

The noise power is set as $\sigma_n^2 = P_{\mathrm{RX}}/\mathrm{SNR}$, \rev{with SNR the signal-to-noise ratio,} where $P_{\mathrm{RX}}$ is the mean power of the noise-free signal (of all targets) over antennas and sub-carriers. The SNR is thus a nominal receive SNR per resource element and per antenna, before the array gain and any integration over pilots or snapshots.

\section{Band Allocation Strategies}
\label{sec:bands}

\begin{figure}[!t]
  \centering
  \includegraphics[width=0.88\columnwidth]{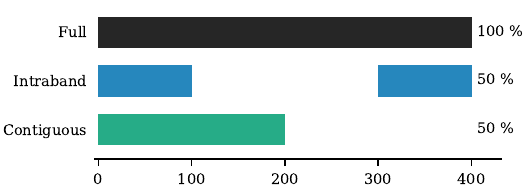}
  \caption{The three band allocations over the \SI{400}{MHz} carrier (axis in MHz).}
  \label{fig:subbands}
\end{figure}

Each allocation keeps a set $\mathcal{N}$ of sub-carriers, a fraction $\rho = |\mathcal{N}|/N$ of the band, and all processing uses only these sub-carriers (Fig.~\ref{fig:subbands}):
\begin{itemize}
  \item \texttt{full} ($\rho = 1$): the whole \SI{400}{MHz} band.
  \item \texttt{intraband} ($\rho = 1/2$): two \SI{100}{MHz} blocks at the two edges of the band.
  \item \texttt{contiguous} ($\rho = 1/2$): one \SI{200}{MHz} block at the start of the band, with the same overall bandwidth and energy as \texttt{intraband} but half of its span.
\end{itemize}

Since the nominal SNR is fixed per resource element, an allocation keeps the same fraction $\rho$ of the energy as of the sub-carriers. \texttt{Intraband} and \texttt{contiguous} thus have less spectrum and less energy than \texttt{full}, which makes any accuracy retained by \texttt{intraband} a stronger result. \rev{The angle and Doppler estimation accuracy does not depend on which sub-carriers are used, but only on the energy, since the antenna aperture and the observation time do not change,} so their error relative to \texttt{full} is expected to be $1/\sqrt{\rho} = \sqrt{2}$ worse. The range also depends on the RMS bandwidth of the pilots used,
\begin{equation}
  \sigma_{f} = \operatorname{std}\big(\{n\Delta_f : n\in\mathcal{P}_{\mathrm{sc}}\cap\mathcal{N}\}\big),
  \label{eq:rms_bw}
\end{equation}
and its error relative to \texttt{full} is expected to be $\sigma_{f,\mathrm{full}}/(\sqrt{\rho}\,\sigma_{f})$. \rev{With one pilot every 128 sub-carriers, $\sigma_{f}$ is \SI{115.3}{MHz} for \texttt{full}. For \texttt{intraband}, it is \SI{152.5}{MHz}, i.e., \SI{32}{\%} larger, since the energy lies at the band edges, which gives a ratio of $1.07$; for \texttt{contiguous}, it is \SI{57.6}{MHz}, half of that of \texttt{full}, which gives a ratio of $2\sqrt{2}\approx 2.83$.}

\section{Estimation Algorithms}
\label{sec:algorithms}

Each of the three estimators returns the azimuth, elevation, range, and speed of every detected target. The number of targets \rev{$K$} is not known and is estimated first\rev{, which gives $\hat K$}: with the minimum description length (MDL) criterion for the two MUSIC variants (as described below), and with a threshold on the normalized spectrum, in a constant false-alarm rate (CFAR) fashion, for the periodogram.

Two of the estimation schemes (periodogram and Beamspace MUSIC) first estimate the DoAs from the spatial covariance of all resource elements. They then form one beam for each estimated DoA, i.e., per target, with a conventional beamformer in the periodogram and a constrained Capon beamformer in Beamspace MUSIC. Dividing the beam output $\vect{w}_k^H\vect{y}[n',m']$ on the pilots by the known pilot symbols $s[n',m']$ gives the channel estimates $\mat{C}_k[n',m']$, where $n'$ and $m'$ index the pilot sub-carriers and the symbols. Assuming one target per beam, they follow the rank-one model
\begin{equation}
  \mat{C}_k\approx\alpha_k\,\vect{a}_f(r_k)\vect{a}_t(f_{D,k})^T,
  \label{eq:pilots_beam}
\end{equation}
with $[\vect{a}_f(r)]_{n'} = e^{-j2\pi n'\Delta_f r/c}$ and $[\vect{a}_t(f)]_{m'} = e^{j2\pi m'T_sf}$, and the range and speed of the target are estimated from $\mat{C}_k$. In contrast, Joint MUSIC estimates angle and range together from the pilots, and the speed per beam.

\subsection{Periodogram}
\label{subsec:fft}
The periodogram is considered as a baseline scheme which uses no model of the signal. The angles are the peaks of the power of a zero-padded ($\times 8$) 2D FFT over the array, averaged over all resource elements (a Bartlett spectrum), and each peak is refined by a local search. For each peak, the conventional beam gives the channel estimates $\mat{C}_k$ of~\eqref{eq:pilots_beam}, and range and speed are given by the maximum of their zero-padded range-Doppler 2D FFT, again refined. Targets are identified as peaks above a threshold. The periodogram is efficient with one target, but resolves two targets in the angular domain only if they are over one beamwidth apart, about $14^\circ$ with eight elements.

\subsection{Beamspace MUSIC}
\label{subsec:music2d}
Beamspace MUSIC here uses the sensing chain of~\cite{bezzetto2026fusion} applied to one band. MUSIC is first used to estimate the DoAs and then to further estimate range and speed in the beamspace of each target. The DoAs are the $\hat K$ peaks of the spectrum
\begin{equation}
  P(\theta,\phi) = \frac{1}{\vect{a}(\theta,\phi)^H\mat{U}_n\mat{U}_n^H\vect{a}(\theta,\phi)},
  \label{eq:music2d_spectrum}
\end{equation}
where $\mat{U}_n$ collects the $N_{\mathrm{RX}}-\hat K$ eigenvectors of the spatial covariance matrix that correspond to the smallest eigenvalues. The covariance is the average of $\vect{y}\vect{y}^H$ over all resource elements of the allocation, and its $\hat K$ largest eigenvectors span the signal subspace. One beam per target is then formed with a constrained Capon beamformer, with unit response towards an estimated DoA, nulls towards the other estimated DoAs, and diagonal loading, which gives the channel estimates $\mat{C}_k$ of~\eqref{eq:pilots_beam}. Range and Doppler are obtained from two 1D MUSIC estimations of model order one, on the rows and on the columns of $\mat{C}_k$. The steering vector $\vect{a}_f$ uses the true sub-carrier index $n'$, so the model accounts for the gap between the two blocks of \texttt{intraband}.

\subsection{Joint MUSIC}
\label{subsec:music3d}
Joint MUSIC is introduced here to improve the separation of targets that share a beam but differ in range, which the other estimators cannot do. It works on the least-squares channel estimates at the pilot resource elements, $\vect{h}[n',m'] = \vect{y}[n',m']/s[n',m']$, of the allocation. Stacking frequency over space, the channel of symbol $m'$ for a single target is, up to a phase common to its entries, the joint steering vector
\begin{equation}
  \vect{v}(\theta,\phi,r) = \vect{a}_f(r)\otimes\vect{a}(\theta,\phi),
  \label{eq:kron_steering}
\end{equation}
so the symbols act as snapshots. The joint covariance would have order $N_pN_{\mathrm{RX}}$, with $N_p$ the number of pilots, far above the $M$ available snapshots, so spatial smoothing is applied to average the covariances of the overlapping $4\times4$ sub-arrays out of the $8\times8$ array. This results in a better condition for the covariance at the price of a smaller aperture. Since the covariance is built on the pilots only (one pilot every 128 sub-carrier), Joint MUSIC also has $128$ times less energy available for the angle estimation than the other estimators. It then maximizes, on angle and range grids with local refinement, the projection $Q(\theta,\phi,r)=\sum_{k=1}^{\hat K}|\vect{u}_k^H\vect{v}(\theta,\phi,r)|^2$ of $\vect{v}$ onto the signal subspace $\{\vect{u}_k\}$. The range steering vector uses the true pilot frequencies, so the full span of \texttt{intraband} is exploited; no smoothing can be applied in the frequency domain, as it would require a uniform sampling in frequency. The speed of each target is estimated by constrained Capon beamforming followed by 1D MUSIC.

\subsection{Positioning}
\label{subsec:positioning}
The position of each target is the intersection of the RX ray along the DoA $\vect{u}$ with the ellipsoid of constant bistatic range whose foci are TX and RX~\cite{bezzetto2026fusion,bistatic}. With $\cos\beta = \vect{u}^T\vect{u}_{\mathrm{RT}}$, where $\vect{u}_{\mathrm{RT}}$ points from RX to TX, the distance from the RX is $r_{\mathrm{RX}} = (r^2-L^2)/\big(2(r-L\cos\beta)\big)$ and the position is \mbox{$\hat{\vect{p}} = \vect{p}_{\mathrm{RX}} + r_{\mathrm{RX}}\vect{u}$}.

\begin{figure*}[!t]
  \centering
  \includegraphics[width=\textwidth]{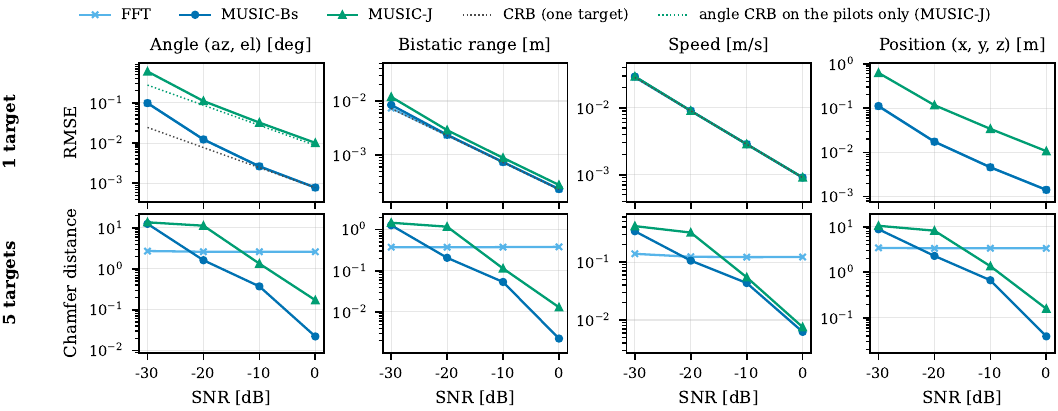}
  \caption{The three estimators on the \texttt{intraband} allocation versus SNR, with one target (top, RMSE) and five targets (bottom, Chamfer distance). Columns: angle, bistatic range, speed, and position. Dotted: Cram\'er-Rao bound (one target; not available for position); for Joint MUSIC, the angle bound is computed on the pilots only, the resource elements it uses (green dotted).}
  \label{fig:algos}
\end{figure*}

\section{Cram\'er-Rao Bound}
\label{sec:crb}

All three estimators are compared with the CRB of the conditional model for one target, in which the complex path amplitude is an unknown deterministic nuisance parameter, as in~\cite{zhu2012tomosar,satish1993crb,wan2024limits}. The Fisher information matrix covers the amplitude, azimuth, elevation, delay, and Doppler shift. As the resource elements form a separable grid in antennas, sub-carriers, and symbols, it is block-diagonal once the amplitude is eliminated, so the bounds for the different parameters are independent. The single-target range and Doppler bounds are~\cite{wan2024limits,zhu2012tomosar}
\begin{equation}
  \sigma_r \geq \frac{c}{2\pi\,\sigma_f\sqrt{2\,\mathrm{SNR}_{\mathrm{out}}}}, \qquad
  \sigma_{f_D} \geq \frac{1}{2\pi\,\sigma_t\sqrt{2\,\mathrm{SNR}_{\mathrm{out}}}},
  \label{eq:crb_closed_form}
\end{equation}
where $\sigma_f$ is the RMS bandwidth, i.e., the standard deviation of the \rev{set of} frequencies of the pilot sub-carriers used, and $\sigma_t$ \rev{that of} the symbol times\rev{: deterministic spreads set by the allocation}. This also holds for irregular samples such as the two blocks of \texttt{intraband}, as in~\cite{zhu2012tomosar}. $\mathrm{SNR}_{\mathrm{out}}$ is the SNR after integration over the pilots. The speed bound is $\lambda\sigma_{f_D}/2$. For the angles, the $2\times2$ block of azimuth and elevation is evaluated numerically, with every resource element as a snapshot; the joint angle bound $\sqrt{\sigma_\theta^2+\sigma_\phi^2}$ is the counterpart of the joint angle error. The energy fraction $\rho$ and the RMS bandwidth $\sigma_f$ give the predictions of Section~\ref{sec:bands}.

\begin{figure*}[!t]
  \centering
  \includegraphics[width=\textwidth]{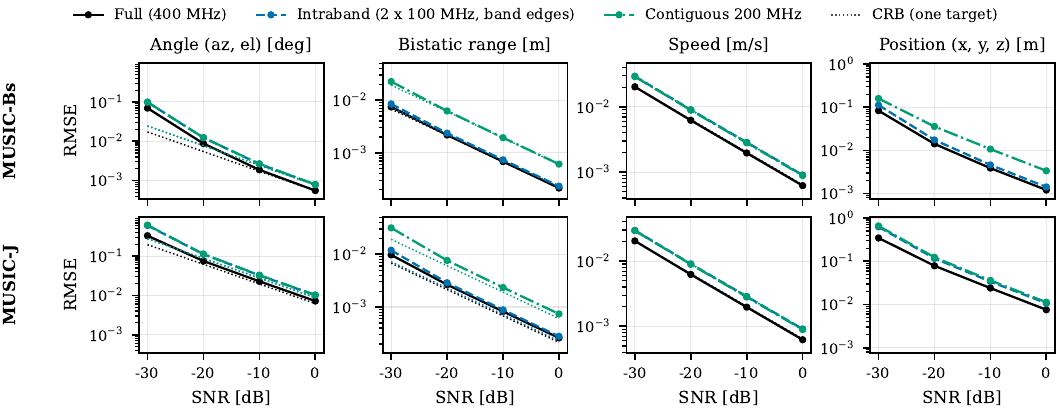}
  \caption{One target: RMSE versus SNR for the three band allocations, for Beamspace MUSIC (top) and Joint MUSIC (bottom). Columns: angle, bistatic range, speed, and position. Dotted: Cram\'er-Rao bound of each allocation (none for position); for Joint MUSIC, the angle bound is computed on the pilots only.}
  \label{fig:bands_n1}
\end{figure*}

\section{Simulation Results}
\label{sec:results}
\subsection{Setup and Metrics}

\begin{table}[!t]
  \centering
  \caption{Simulation parameters.}
  \label{tab:params}
  \small
  \setlength{\tabcolsep}{2pt}
  \begin{tabular}{@{}ll@{}}
    \toprule
    Carrier $f_c$, bandwidth $B$ & \SI{6.7}{GHz}, \SI{399.36}{MHz} \\
    Sub-carriers $N$, spacing $\Delta_f$ & 13312, \SI{30}{kHz} \\
    Symbols $M$, pilots & 280 (QPSK), 1 per 128 sub-carriers \\
    TX (UE) & 1 antenna, \SI{23}{dBm}, at $(0,50,5)$~m \\
    RX (BS) & $8\times8$ UPA, $d=\lambda/2$, at $(0,0,5)$~m \\
    Targets & $\sigma_k = \SI{1}{m^2}$, speed $\leq\SI{10}{km/h}$ \\
    Scene box [m] & $x\in[-15,15]$, $y\in[10,40]$, $z\in[1,4]$ \\
    SNR, $N_{\mathrm{active}}$ & $-30$ to \SI{0}{dB} (step \SI{10}{dB}); 1 and 5 \\
    Monte Carlo & 30 scenes $\times$ 100 noise realizations \\
    \bottomrule
  \end{tabular}
\end{table}

The link of Section~\ref{sec:system} is simulated with the parameters of Table~\ref{tab:params} for the three allocations and the three estimators. The results are averaged over 30 random scenes with 100 noise realizations each, the same for all estimators and allocations.
The number of targets is unknown to the estimators and is estimated by the MDL criterion for the MUSIC-based schemes and by a threshold on the normalized spectrum for the periodogram.
With one target, the error is presented as the \rev{root-mean-square error (RMSE)} over all Monte Carlo trials and scenes of the joint azimuth-elevation error (degrees), the bistatic range error (m), the speed error (m/s), and the position error (m) of Section~\ref{subsec:positioning}. With five targets, the estimated and true sets may differ in size and have no ordering, so an error per target is not defined. We therefore use the symmetric Chamfer distance~\cite{bezzetto2026fusion}, the average distance from each estimated target to the closest true one and vice versa. It needs no association between the sets and penalizes both missed and spurious targets. The bound, averaged over the same scenes, is available for one target, for the angle, the range, and the speed.

\begin{figure*}[!t]
  \centering
  \includegraphics[width=\textwidth]{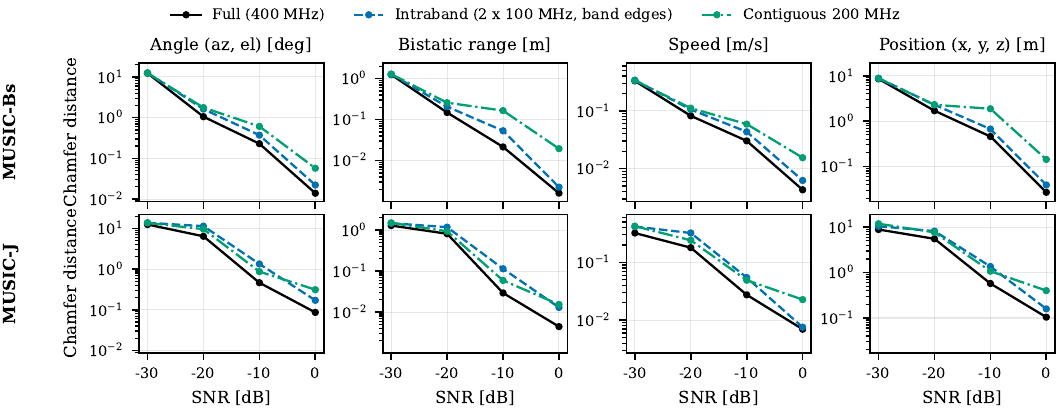}
  \caption{Five targets: Chamfer distance versus SNR for the three allocations, for Beamspace MUSIC (top) and Joint MUSIC (bottom); columns as in Fig.~\ref{fig:bands_n1}.}
  \label{fig:bands_n5}
\end{figure*}

\subsection{Comparison of Estimators}
Fig.~\ref{fig:algos} compares the estimators for \texttt{intraband}. With one target, the periodogram and Beamspace MUSIC are on the bound from \SI{-10}{dB} upwards (within $9\,\%$ of it in angle, $2\,\%$ in range, and $3\,\%$ in speed): with a single target, the conventional processing is already efficient and a more advanced estimator brings no gain. Below \SI{-10}{dB}, the angle error of the periodogram and Beamspace MUSIC moves away from the bound, to $1.6$ times it at \SI{-20}{dB} and $4$ times it at \SI{-30}{dB}. In comparison, Joint MUSIC has a range error $1.21$ to $1.26$ times the bound, and an angle error about $13$ times the bound reached by the other two estimators. This larger angular error is due to the fact that Joint MUSIC estimates the angle from the pilots only, with $1/128$ of the energy, which gives an error $\sqrt{128}\approx 11.3$ times larger. With respect to the angle bound computed on the pilots alone (dotted in Fig.~\ref{fig:algos}), Joint MUSIC is within $1.15$ to $1.19$ from \SI{-10}{dB} upwards, the rest being consistent with the $4\times4$ aperture of the smoothing.

With five targets, the performance of the estimators differs significantly. The periodogram finds only three of the five targets at every SNR, and its error is flat (about $2.5^\circ$ and \SI{35}{cm}): it is limited by resolution and not by noise, since targets less than one beamwidth apart cannot be separated, whatever their range. Beamspace MUSIC is the most accurate: it finds all targets from \SI{0}{dB}, $4.7$ of five at \SI{-10}{dB}, and breaks down only at \SI{-30}{dB}, where MDL retains a single target. Joint MUSIC needs about \SI{10}{dB} more SNR to find all targets ($1.5$ of five at \SI{-20}{dB}, $4.4$ at \SI{-10}{dB}) and, once it does, its angle error is larger because it uses only the pilots and the smoothing, so it is less accurate than Beamspace MUSIC in these scenes. Only at \SI{-30}{dB}, where MDL retains a single target, does the periodogram outperform MUSIC.

\subsection{Comparison of Frequency Band Allocations}
\label{subsec:bands_cmp}

Fig.~\ref{fig:bands_n1} compares the different band allocations for one target. The description below refers to \SI{-10}{dB}, a realistic SNR per resource element, and the performance is compared to \texttt{full}.

\textbf{Range.} For Beamspace MUSIC, the \texttt{intraband} range error is $1.08$ times that of \texttt{full}. The same holds for the periodogram ($1.08$) and Joint MUSIC ($1.07$), so the result does not depend on the estimator. This agrees with Section~\ref{sec:bands}: \texttt{intraband} loses a factor $\sqrt{2}$ in energy but has a larger RMS bandwidth, for a predicted ratio of $1.07$.

\textbf{Span, not spectrum.} The \texttt{contiguous} allocation has the same overall bandwidth and energy as \texttt{intraband}, yet its range error is $2.8$ times worse than that of \texttt{full} for Beamspace MUSIC and the periodogram, while its angle and speed errors are equal to those of \texttt{intraband}. For all estimators, the angle and speed errors of both allocations are $1.41$ to $1.46$ times those of \texttt{full}, close to $\sqrt{2}$.

\textbf{Five targets.} Fig.~\ref{fig:bands_n5} shows the comparison with five targets, where the Chamfer distance also reflects missed targets. For Beamspace MUSIC, which finds all targets from \SI{0}{dB}, the \texttt{intraband} range error at \SI{0}{dB} is $1.4$ times that of \texttt{full}, against $12$ times for \texttt{contiguous}, and the angle error $1.6$ times, against $4.1$. At \SI{-10}{dB}, \texttt{intraband} is still clearly better than \texttt{contiguous}: the range error is \SI{5.3}{cm} against \SI{16.5}{cm}, and $4.7$ targets are found against $4.4$. Joint MUSIC follows the same ordering in angle ($2.0$ against $3.6$ times the error of \texttt{full} at \SI{0}{dB}), with a smaller advantage in range. For the periodogram, the error is dominated by missed targets and does not depend on the allocation, so ratios are not meaningful.

\textbf{Position.} The position error follows the range error: with one target and Beamspace MUSIC, the RMSE of \texttt{full}, \texttt{intraband}, and \texttt{contiguous} is $0.39$, $0.46$, and \SI{1.07}{cm} at \SI{-10}{dB}, the same as for the periodogram. The position error of Joint MUSIC is worse because its angle error is larger and yields errors of $2.4$, $3.4$, and \SI{3.6}{cm} for the three allocations. With five targets, the Chamfer distance of Beamspace MUSIC at \SI{0}{dB} is \SI{2.7}{cm}, \SI{3.9}{cm}, and \SI{14}{cm} for the three band allocations. This compares to the Chamfer distance of \SIrange{3.2}{3.4}{m} obtained with the periodogram.
In summary, as the delay bound of~\cite{wan2024limits} predicts for one target, the sensing pilots are best placed at the two band edges, also for several targets.

\section{Conclusion}
\label{sec:conclusion}
We compared three estimation schemes and three frequency band allocations for bistatic intraband sensing. With one target, all estimators for the \texttt{intraband} allocation perform close to their theoretical bound: the periodogram and Beamspace MUSIC reach the CRB, while Joint MUSIC has a larger angle error, because it estimates the angle from the pilots only and requires spatial smoothing. With five targets, the estimation scheme determines how many targets are resolved: from \SI{-10}{dB} RX SNR, the MUSIC-based schemes detect more targets than the periodogram, which only detects about three out of the five targets, and thus achieve a lower Chamfer distance. Beamspace MUSIC gives the best overall performance results, assuming one target per beam.

We then compared the performance of the different frequency band allocations of the sensing signal for the MUSIC-based schemes. With half of the spectrum and half of the energy, two blocks at the band edges match the full-band range accuracy within a few percent for a single target, with every estimator, and lose only a factor $\sqrt{2}$ in angle and speed, whereas a contiguous block with the same overall bandwidth is $2.8$ times worse in range. The range accuracy is thus set by the frequency span, and the same ordering holds for the position. With five targets, \texttt{intraband} remains close to \texttt{full} and clearly better than \texttt{contiguous}. In practice, the sensing pilots of a coherent band allocation are best placed at its two edges, leaving the resources in the middle for communication. Future work includes considering the clock offset between TX and RX, extended targets, other geometries, and learning-based estimators on ray-traced channels.

\bibliographystyle{IEEEtran}
\bibliography{biblio}

\end{document}